\documentclass[conference]{IEEEtran}
\pdftrailerid{}
\usepackage{cite}
\usepackage{amsmath,amssymb,amsfonts}
\usepackage{algorithmic}
\usepackage{graphicx}
\usepackage{float}
\usepackage{textcomp}
\usepackage{xcolor}
\usepackage{booktabs}
\usepackage{array}
\usepackage{tabularx}
\usepackage{threeparttable}
\usepackage{url}
\usepackage{balance}
\usepackage[hidelinks]{hyperref}
\def\BibTeX{{\rm B\kern-.05em{\sc i\kern-.025em b}\kern-.08em
    T\kern-.1667em\lower.7ex\hbox{E}\kern-.125emX}}
\newcolumntype{L}[1]{>{\raggedright\arraybackslash}p{#1}}
\newcolumntype{C}[1]{>{\centering\arraybackslash}p{#1}}
\newcolumntype{Y}{>{\raggedright\arraybackslash}X}
\graphicspath{{PRISM_figures/}}
\usepackage{eso-pic}
\newcommand{\ieeenotice}{%
  \copyright\ 2026 IEEE. Personal use of this material is permitted.
  Permission from IEEE must be obtained for all other uses, in any current
  or future media, including reprinting/republishing this material for
  advertising or promotional purposes, creating new collective works, for
  resale or redistribution to servers or lists, or reuse of any copyrighted
  component of this work in other works.}
\newcommand{\ieeecite}{%
  R. Bhosle, ``PRISM: Workload-Aware Autonomous Network Fault Recovery
  for Hyperscale AI Training Fabrics,'' \emph{2026 IEEE 19th International
  Conference on Cloud Computing (CLOUD)}, Sydney, Australia, 2026,
  pp.~341--351, doi: 10.1109/CLOUD72782.2026.00045.}
\begin{document}

\title{PRISM: Workload-Aware Autonomous Network Fault Recovery for Hyperscale AI Training Fabrics}

\author{\IEEEauthorblockN{Rohan Bhosle}
\IEEEauthorblockA{\textit{Microsoft} \\
Redmond, USA \\
bhoslerohan@gmail.com}
}

\maketitle
\AddToShipoutPictureBG*{%
  \AtPageUpperLeft{%
    \hspace*{0.625in}%
    \raisebox{-0.2in}{\parbox[t]{7in}{\scriptsize
      \ieeenotice\ This is the accepted version. Published version:
      \ieeecite}}}}

\begin{abstract}
At hyperscale, a 16,384-GPU cluster experiences a hardware
fault roughly every 3 hours, forcing checkpoint restart and discarding
all GPU work since the last checkpoint. Existing network-layer recovery
in RDMA training fabrics is workload-oblivious: tensor-parallel (TP),
pipeline-parallel (PP), and data-parallel (DP) collectives receive
identical post-fault treatment despite order-of-magnitude differences in
latency tolerance. A single link failure therefore creates three coupled
problems: tier-blind ECMP scatters latency-critical TP collectives
across mismatched paths, uniform congestion response slows TP barriers
as aggressively as DP gradients, and queue-pair (QP) migration ignores
per-job sunk-compute exposure. PRISM is, to our knowledge, the first
workload-aware autonomous network fault-recovery mechanism for
hyperscale AI training fabrics. It formulates post-fault recovery as a
coupled transient over rate admission, path assignment, and migration
ordering, and implements a four-phase Parallelism-Tier Fast Recovery
Protocol. PRISM combines parallelism-tier-differentiated ECMP,
FRR-triggered asymmetric rate-admission pre-marking, and
checkpoint-elapsed-time-prioritized QP migration, each with a formal
guarantee. We further provide initial hardware evidence on a real
single-node 4x H100 SXM NCCL testbed: injecting 1 ms of extra delay into
one rank increases TP p95 collective latency by 7.0x, versus 1.57x for
PP and 1.13x for DP, while throttling a background all-reduce cuts TP
p95 latency from 2.49x of TP-only under continuous overlap to 0.52x of
TP-only. Under reference 16,384-GPU parameters, PRISM completes
end-to-end recovery in 1,065 ms, satisfies the sub-2-second target, and
raises service availability from 94.8\% to approximately 99.99\%.
\end{abstract}


\section{Introduction}\label{introduction}

Modern hyperscale artificial intelligence (AI) training clusters
comprise tens of thousands of graphics processing units (GPUs) connected
by high-radix Remote Direct Memory Access (RDMA) fabrics. When a single
link or switch fails, the job falls back to its last checkpoint and
replays all computation since then. This replay cost accumulates
rapidly. On a 16,384-GPU cluster with faults every 3 hours [1] and
30-minute GPU-memory-based checkpoint intervals (Table II), each fault
rolls back an average of 15 minutes of compute across all 16,384 GPUs
(the expected rollback under memoryless fault arrivals is T\textsubscript{ckpt}/2).
Shorter intervals reduce losses per-fault but do not change the mean
time to recover (MTTR) or availability gain of PRISM
(Parallelism-tier-Responsive Intelligent Self-healing Mechanism). At
approximately 0.33 faults/hour [1], the annual exposure is:

\begin{equation}
W_{\mathrm{loss}} = N_{\mathrm{GPU}} \times \left(\frac{T_{\mathrm{ckpt}}}{2}\right) \times \lambda_{\mathrm{fault}} \times 8{,}760
\end{equation}

That works out to roughly 2,890 fault events per year. Each one wastes
about 4,096 GPU-hours (half the checkpoint window across all 16,384
GPUs). Substituting N\textsubscript{GPU} = 16,384, T\textsubscript{ckpt}
= 30 min, $\lambda_{\mathrm{fault}}$ $\approx$ 0.33/hr [1]. The cluster consumes
approximately 11.8 million GPU-hours annually in checkpoint rollback
alone. Cluster operational availability under the baseline 10-minute
MTTR is 94.8\% (6); replacing that MTTR with PRISM's
1.065 s recovery yields $\approx$99.99\% (7), with the fabric-scope figure
reaching $\approx$99.9992\% (Section IV).

Fault recovery systems like SHIFT [2], ByteRobust [3], and R2CCL
[4] remain workload-oblivious at the fabric layer, while Adaptra
[5] focuses on pipeline-parallel stragglers rather than tier-aware
fabric recovery; Meta's RDMA over Ethernet paper [6]
addresses diagnosis rather than workload-aware recovery. Every RDMA
Queue Pair (QP) is treated uniformly, regardless of the collective
communication tier to which it belongs, despite the enormous
service-level agreement (SLA) gap between tiers. Tensor-parallel (TP)
AllReduce barriers need sub-50 ms recovery (SLA\textsubscript{TP} $\approx$
25--50 ms), while data-parallel (DP) gradient sync can tolerate
800--2,000 ms (SLA\textsubscript{DP} $\approx$ 800 ms typical), bounded below by
forward-pass duration. That is a 16$\times$ spread. After a fault, rerouting a
TP QP over a high-latency backup path stalls the entire job, whereas
doing the same for a DP QP has negligible impact. ByteRobust [3] and
FT-HSDP [7] handle machine-eviction and replica-join recovery well,
but they hand off network-layer fault handling to vanilla Fast Reroute
(FRR) and Priority Flow Control (PFC), which remain oblivious to these
tier differences. When a TP collective stalls under synchronous data
parallelism, the resulting delay can cascade across pipeline stages
[5] and synchronized DP replicas [8]. Job progress is therefore
delayed until the stalled collective recovers. Yet tier-oblivious
systems force the most latency-sensitive tier to wait in the same queue
as latency-tolerant DP traffic.

This paper presents PRISM, which replaces the workload-oblivious
assumption with three contributions:

C1: PT-ECMP (Parallelism-Tier-Differentiated ECMP Path Selection).
Equal-Cost Multi-Path (ECMP) weights get recomputed through a
tier-stratified objective that routes TP traffic to the lowest-latency
paths, pipeline-parallel (PP) traffic to the highest-bandwidth paths,
and DP traffic through standard utilization-balanced hashing. A
QP-to-Tier Table (QTT) binds NVIDIA Collective Communications Library
(NCCL) communicator groups to fabric-layer QPs using operator-configured
User Datagram Protocol (UDP) source-port bands. By assigning all QPs
within a communicator group to latency-matched paths, PT-ECMP eliminates
the straggler bound that tier-blind rerouting imposes on AllReduce rings
(Theorem 1).

C2: FRAP (FRR-Triggered Rate Admission Pre-marking). After FRR redirects
traffic away from a failed link, the sudden surge on backup paths can
trip PFC xOFF thresholds. Pause frames then propagate upstream, stalling
TP collectives on paths that had nothing to do with the original
failure. FRAP therefore uses a two-stage response: a Local Agent on the
affected switch applies a coarse ECN pre-mark immediately on any backup
path whose immediate post-cutover load crosses the local trigger in (11)
[9], and the Global Orchestrator refines the tier-asymmetric marks
within the 15 ms FRAP window. ECN-responsive control loops begin
sender-side multiplicative rate reduction after the first ECN-marked
packet is returned as congestion feedback; Theorem 2 requires only that
this first sender-side decrease arrive before the local surge window
closes (T\textsubscript{local},p + T\textsubscript{CC} \textless{}
T\textsubscript{surge},p). FRAP then applies asymmetric rate treatment,
with minimal reduction for TP barriers and maximum for DP gradients,
while the later control loop continues refining rates over the same
recovery window.

C3: CETPQM (Checkpoint-Elapsed-Time-Prioritized QP Migration). CETPQM
crosses the network/application boundary to sequence recovery by
sunk-compute loss. QP migration groups get sorted by how much compute
they stand to lose: Priority(j) = min($\tau_j$,
T\textsubscript{ckpt}) $\times$ N\textsubscript{j} $\times$ c\textsubscript{h}. Jobs
with the most unprotected GPU-hours go first. Under the homogeneous
reference model where per-job migration times are equal, this priority
ordering coincides with weighted shortest processing time (WSPT) and is
optimal for single-machine weighted completion time [10]. Migration
proceeds in this order until the QP migration bandwidth budget is
exhausted.

Each mechanism carries a formal guarantee. PT-ECMP computes
tier-consistent post-fault routing weights on the FRAP-stabilized path
set (Theorem 1). FRAP provides a sufficient path-local no-xOFF condition
for the immediate post-FRR transient (Theorem 2). CETPQM minimizes
portfolio sunk-compute loss via exchange argument under equal per-job
migration time (Theorem 3). All three trace back to Theorem 0. PRISM
runs on a three-tier model context protocol (MCP) agent hierarchy that
correlates telemetry across fabric and job layers over the full
16,384-GPU cluster; the first FRAP coarse mark is local, and the Global
Orchestrator performs the later refinement [9]. We further
complement the formal analysis with a real single-node 4x H100 SXM NCCL
testbed study that directly validates the paper's
tier-sensitivity and contention-management premises under controlled
injected-delay and overlap stress.

\section{Related Work}\label{related-work}

\subsection{Fault Diagnosis and
Detection}\label{fault-diagnosis-and-detection}

Silent packet drops in RDMA fabrics are diagnosed through RDMA hardware
counters such as out-of-sequence (OOS) tallies, link-flap counters, and
local ACK timeouts (LAT) collected across switches and NICs;
Meta's production fabric [6] uses these three
counters to identify and root-cause network issues. The limitation is
that there is no cross-layer attribution from a dropped QP back to a
specific job. PRISM's telemetry plane fills that gap
with a seven-source telemetry registry (Table I). In PRISM, Rack Agents
collect host-side packet-drop signals using eBPF hooks (host drop
signals) and correlate them with DCQCN ECN marks; all seven sources are
polled concurrently with target MTTD \textless{} 500 ms.

\subsection{RDMA-Layer Recovery}\label{rdma-layer-recovery}

SHIFT [2] provides application-transparent cross-NIC RDMA QP
failover through a user-space RDMA layer implemented in rdma-core.
ByteRobust [3] operates at machine-eviction granularity, detecting
and isolating faulty machines while achieving 97\% ETTR in a three-month
9,600-GPU training job. R2CCL [4] extends NCCL to redistribute
bandwidth across surviving paths in a topology-aware manner. FT-HSDP
[7] tackles replica-level recovery at 100K-GPU scale, letting
healthy replicas keep training while a failed one recovers. ICCL
[11] is the closest recent library-layer reliability result: it adds
primary-backup QPs and a transient anomaly monitor to tolerate RNIC port
failures. None of these systems formulates a fabric-layer TP/PP/DP-aware
post-fault rerouting and transient-admission problem coupled to
checkpoint-exposure-aware restoration ordering. PRISM is complementary:
it handles that fabric-level recovery loop rather than the library-layer
or replica-layer pieces addressed by the systems above.

\subsection{Parallelism-Tier-Aware
Systems}\label{parallelism-tier-aware-systems}

Adaptra [5] comes closest to PT-ECMP. It recovers PP traffic through
CPU-side RDMA offload at the application layer, sitting above NCCL.
However, it never touches fabric-layer ECMP, ignores TP/DP tolerance
differences, and has no view of checkpoint elapsed time. PT-ECMP goes
further: it introduces a sub-classification inside AI training traffic,
below the commodity Differentiated Services Code Point (DSCP) boundary
[12], deriving per-tier ECMP objectives from how each collective
actually blocks.

\subsection{Checkpoint and Job State
Systems}\label{checkpoint-and-job-state-systems}

SHIFT [2] provides transport-level RDMA fault tolerance but does not
incorporate job checkpoint state into post-fault network recovery.
CASSINI [13] schedules jobs pre-fault to interleave their
communication phases, but offers nothing for post-fault QP migration. To
our knowledge, no existing system combines network-layer recovery with
per-job checkpoint age in the recovery loop. CETPQM does so by querying
the training runtime or job scheduler for each job's
checkpoint elapsed time and using NVIDIA Data Center GPU Manager (DCGM)
[14] for complementary GPU/job telemetry, health, and
process-accounting signals, allowing PRISM to estimate how much
computation is at risk.

\subsection{PFC Congestion and
Deadlock}\label{pfc-congestion-and-deadlock}

Meta's PFC watchdog [6] detects sustained pause conditions caused by
deadlocks or faulty endpoints, while Tagger [15] prevents PFC
deadlock through topology tagging; multi-queue ECN marking [16]
improves congestion signaling in mixed-priority fabrics. FRAP is
different from rate-based approaches like RoCC [17] because it is
triggered by a fault-recovery event rather than by steady-state
congestion. In the revised design, the first safety-critical action is
path-local: a switch-side coarse pre-mark fires immediately on the
affected backup path, while the Global Orchestrator uses its broader
visibility to refine the tier-asymmetric marks over the 15 ms FRAP
window [9].

\subsection{QoS Traffic
Classification}\label{qos-traffic-classification}

DSCP-based separation of training from storage/control traffic is
standard practice (Meta [6], Arista [12], Cisco [18]), and
recent work goes further: MLT [19] classifies gradients by
importance at the transport layer, while UCCL [20] provides a
software-defined transport layer enabling multipath routing for GPU
networking. None of them sub-classify within training traffic itself.
PT-ECMP does, splitting training traffic into three recovery tiers
(TP/PP/DP) based on Theorem 0.

\section{System Model}\label{system-model}

\subsection{Network Model}\label{network-model}

The reference training fabric (Fig. 1) is a three-tier Clos topology G =
(V, E) serving 16,384 GPUs across K = 128 racks (128 GPUs per rack),
with node-link redundancy r $\geq$ 2. GPUs are connected at the ToR layer;
ToRs aggregate to spine; spines connect to super-spine. All links in the
reference deployment are 400 Gbps RDMA-capable, with ECN-capable
congestion control [21] and Swift-style delay-based signals
[22]. Meta [6] supports the use of 400 Gbps interconnects and
collective/network co-tuning at scale, while the exact Clos topology,
uplink count, and FRR timing used here are PRISM reference-deployment
assumptions summarized in Table II. PFC is enabled with an xOFF pause
threshold of 0.75 of buffer capacity (Table II). An out-of-band frontend
control plane provides sub-10 ms MCP propagation latency (Section VIII).

\begin{figure}[H]
\centering
\includegraphics[width=0.78\columnwidth]{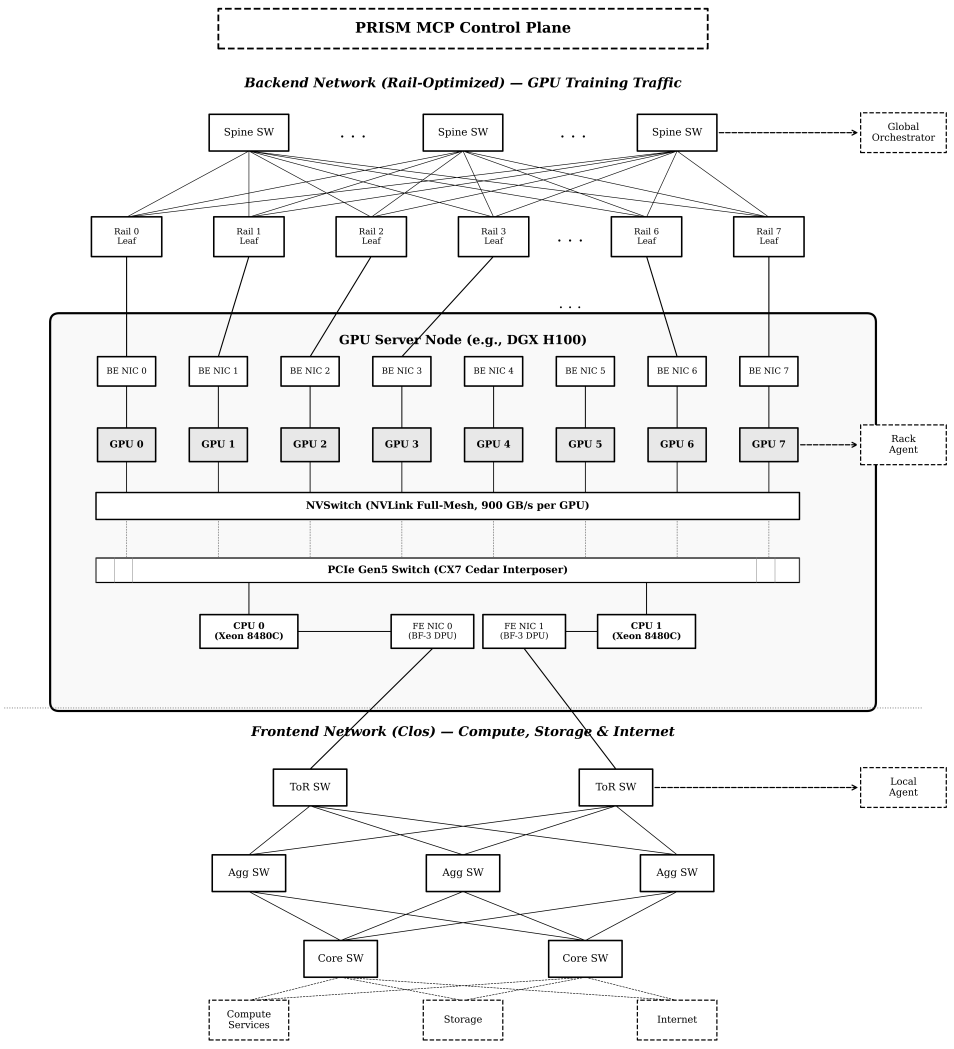}
\caption{PRISM dual-network topology. Backend: rail-optimized training fabric. Frontend: compute, storage, and control traffic. MCP spans both networks via a Global Orchestrator, Rack Agents, and ToR Local Agents.}
\label{fig:topology}
\end{figure}

\subsection{Fault Model}\label{fault-model}

The fault model covers transient link failures (exponential
inter-arrival, $\lambda$ $\approx$ 0.33/hr [1]), silent packet drops treated as a
non-FRR fault class and, in PRISM, detected using host-side packet-drop
signals collected via eBPF hooks, with ECN correlation used for
recovery, and switch application-specific integrated circuit (ASIC)
hangs caught by watchdog timers. For link failures, detection is
concurrent with FRR activation; for non-FRR faults, PRISM assumes
detection adds at most 100 ms (Table I). Under PRISM's
1,065 ms recovery, the probability that a second fault arrives during
recovery is 0.0098\% (Section VII), so fault overlap is negligible.
Multi-switch correlated failures are out of scope; those need
topology-level redesign.

\subsection{Theorem 0: Parallelism-Tier Latency
Hierarchy}\label{theorem-0-parallelism-tier-latency-hierarchy}

\emph{Theorem 0:} Let SLA\textsubscript{TP}, SLA\textsubscript{PP},
SLA\textsubscript{DP} denote the recovery SLA for tensor-parallel,
pipeline-parallel, and data-parallel traffic respectively. Then, at
typical operating points, SLA\textsubscript{TP} $\ll$ SLA\textsubscript{PP}
\textless{} SLA\textsubscript{DP}. In general, SLA\textsubscript{TP} is
governed by the smaller of transport retransmission timeout and TP
collective blocking latency, SLA\textsubscript{PP} scales with pipeline
depth and microbatch time, and SLA\textsubscript{DP} is bounded by
forward-pass duration. For the reference deployments considered here:

\begin{equation}
\mathrm{SLA}_{\mathrm{TP}} \approx 25\text{--}50\,\mathrm{ms}
\end{equation}

\begin{equation}
\mathrm{SLA}_{\mathrm{PP}} \approx 300\text{--}700\,\mathrm{ms}
\end{equation}

\begin{equation}
\mathrm{SLA}_{\mathrm{DP}} \approx 800\text{--}2{,}000\,\mathrm{ms}
\end{equation}

These ranges are consistent with large-model training configurations
such as Llama 3 pretraining with TP = 8 and PP = 16 on 16,384 GPUs over
400G RDMA fabrics [6], [23]. This yields a typical 16$\times$ TP-to-DP
spread (800/50 = 16).

Proof: TP AllReduce is a blocking barrier [8]. If any path adds
latency beyond the TP blocking window in (2), the entire tensor-parallel
group stalls. PP can absorb substantially more delay before the pipeline
drains, on the order of the PP recovery window in (3) [8]. DP
gradient synchronization is the most forgiving because it overlaps with
forward computation (and, on some fabrics, may also benefit from
in-network aggregation [24]), tolerating delay on the order of the
DP recovery window in (4). Therefore, uniform ECMP is wrong for
post-fault recovery: routing a TP flow onto a high-latency backup path
adds delay on the order of the TP blocking window in (2), stalling the
collective every iteration and reducing Model FLOPs Utilization (MFU). $\square$

\subsection{PRISM Availability Model}\label{prism-availability-model}

System availability is A = MTBF / (MTBF + MTTR), where mean time between
failures (MTBF) and mean time to repair (MTTR) are mean values, valid
for any renewal process regardless of repair-time distribution.
PRISM's target is mean time to detect (MTTD) + MTTR $\leq$ 2
s (5). That gives:

\begin{equation}
\mathrm{MTTD} + \mathrm{MTTR} \leq T_{\mathrm{SLA}} = 2\,\mathrm{s}
\end{equation}

\begin{equation}
A_{\mathrm{baseline}} = \frac{\mathrm{MTBF}}{\mathrm{MTBF} + \mathrm{MTTR}_{\mathrm{baseline}}} \approx 94.8\%
\end{equation}

\begin{equation}
A_{\mathrm{PRISM}} = \frac{\mathrm{MTBF}}{\mathrm{MTBF} + \mathrm{MTTR}_{\mathrm{PRISM}}} \approx 99.99\%
\end{equation}

MTTR\textsubscript{baseline} = 0.167 hr (10 min) is the conservative end
of checkpoint-restart recovery (Table II); MTTR\textsubscript{PRISM} =
1.065 s $\approx$ 0.000296 hr follows from (15). For the 2 s SLA in (5), the
nominal recovery time is 1,065 ms from (15), the worst-case recovery
time is 1,105 ms (Table II / composition check), and for non-FRR faults
PRISM assumes MTTD $\leq$ 100 ms (Table I).

A note on scope: the $\approx$3.05 hr MTBF covers all cluster faults [1] and
is used throughout as a conservative whole-cluster bound. If PRISM is
scoped only to the Network Switch/Cable category, which accounts for
8.4\% of unexpected interruptions [23], the effective fabric-scope
MTBF becomes $\approx$3.05 / 0.084 $\approx$ 36.3 hr and the fabric-scope availability
reaches A\textsubscript{PRISM} $\approx$ 99.9992\% for MTTR = 1.065 s.

For the dominant fault class (link failures), detection is concurrent
with Phase 1a FRR activation; for non-FRR faults (silent drops, ASIC
hangs), PRISM assumes detection via host-side packet-drop signals
collected via eBPF hooks or watchdog timers adds at most 100 ms (Table
I), well within the 2 s SLA margin. Equation (15) therefore subsumes
MTTD for the dominant link-failure class; the 2 s SLA (5) provides
headroom for non-FRR detection overhead.

\subsection{Coupled Recovery Problem
Formulation}\label{coupled-recovery-problem-formulation}

Consider a fault at time t\textsubscript{0}. Let S\textsubscript{surge}
be the redirected traffic volume, P the set of surviving paths (residual
capacities \{C\textsubscript{p}\}), Q the active QPs split by tier
\{Q\textsubscript{TP}, Q\textsubscript{PP}, Q\textsubscript{DP}\}, and J
the running jobs with checkpoint ages \{$\tau_j$\}. We need
three things at once: (1) an ECN injection schedule that prevents PFC
cascades on P within T\textsubscript{surge}; (2) a tier-stratified path
assignment w: Q $\times$ P $\to$ [0,1] that minimizes TP completion time
subject to capacity constraints; and (3) a QP migration order $\sigma$: Q $\to$ $\mathbb{Z}$
that minimizes total sunk-compute loss subject to per-rack activation
rate R\textsubscript{local}. These three subproblems are coupled. The
ECN schedule changes the residual capacity available for path
assignment, and path assignment dictates which QPs still need migration.
PRISM tackles this through its four-phase Parallelism-Tier Fast Recovery
Protocol (PT-FRP) (phases 1a $\to$ 1b $\to$ 2a $\to$ 2b), ordered to respect these
physical dependencies.

\section{PT-ECMP: Parallelism-Tier-Differentiated
ECMP}\label{pt-ecmp-parallelism-tier-differentiated-ecmp}

\subsection{Motivation}\label{motivation}

Standard ECMP hashes flows across equal-cost paths for utilization
balance. After a fault, the surviving paths are anything but equal: some
are more congested, others have extra hops. Theorem 0 tells us TP
traffic needs the low-latency path even if it wastes bandwidth, while DP
traffic should take the high-utilization path even if latency is worse.
The existing two-tier DSCP split (training vs. storage) cannot make this
distinction because it lumps all training traffic together.

\subsection{QP-to-Tier Table (QTT) --- Algorithm
1}\label{qp-to-tier-table-qtt-algorithm-1}

Algorithm 1 (QTT Registry Maintenance): When a job launches, the Global
Orchestrator ingests communicator metadata from the training runtime or
launcher and tags each group as TP, PP, or DP. The QTT then maps these
group IDs to active QPs using operator-configured disjoint UDP
source-port bands per collective type (e.g., TP: 40000-41999, PP:
42000-43999, DP: 44000-45999), deliberately reusing the RoCEv2 ECMP
entropy field as a tier-classification hook [25]. The table
refreshes within 200 ms of any job launch or termination. If port
conventions ever change, unrecognized flows fall back to DP (the most
tolerant tier), so the system fails safe (Section IX-C).

\subsection{Tier-Stratified ECMP Objective --- Theorem
1}\label{tier-stratified-ecmp-objective-theorem-1}

For a set P of candidate paths and Q of QP groups, define the
tier-stratified ECMP weight w\_i $\in$ [0,1] for each tier, distributed
across paths i $\in$ P in proportion to the following per-tier objectives:

\begin{subequations}
\begin{equation}
w_i(\mathrm{TP}) \propto \frac{1}{h_i + \alpha \times M_i}
\end{equation}

\begin{equation}
w_i(\mathrm{PP}) \propto B_i - \beta \times M_i
\end{equation}

\begin{equation}
w_i(\mathrm{DP}) = \mathrm{standard\ ECMP\ utilization\ hash}
\end{equation}
\end{subequations}

\noindent\textit{Latency-first (TP), bandwidth-first (PP), and utilization-first (DP) weighting policies.}

Here \(h_{i}\) is the number of switch hops on path \(i \in P\) (derived
from the Clos topology), \(M_{i}\) is the per-path ECN mark count
observed after FRAP settles (Table I), and \(B_{i} = C_{i} - U_{i}\) is
the residual bandwidth on path \(i\), where \(C_{i}\) is the link
capacity and \(U_{i}\) the link utilization (Table I: Link util. feed).
Default values $\alpha$ = 1.0, $\beta$ = 1.0; Theorem 1 holds for any $\alpha$, $\beta$
\textgreater{} 0. Paths with non-positive \(w_{i}(PP)\) are excluded
from the PP candidate set; at least one path with positive residual
bandwidth exists after FRAP stabilization.

\emph{Theorem 1 (PT-ECMP Weight Construction):} Under FRAP-stabilized
residual capacities (Phase 1b), the tier-stratified weights in (8a)-(8c)
compute tier-consistent routing preferences in O(\textbar P\textbar{} +
\textbar Q\textbar): TP weights monotonically favor smaller
\(\left( h_{i} + \alpha \times M_{i} \right)\), PP weights monotonically
favor larger \(\left( B_{i} - \beta \times M_{i} \right)\) over the
admissible positive-bandwidth path set, and DP retains standard ECMP
hashing.

Proof by tier-decomposability: given the QTT partition and the
FRAP-stabilized admissible path set, each tier depends only on per-path
metrics (\(h_{i}\), \(M_{i}\), \(B_{i}\)). In (8a), 1 /
\(\left( h_{i} + \alpha \times M_{i} \right)\) is strictly decreasing in
the TP cost term, so lower-cost TP paths receive larger weights. In
(8b), \(B_{i} - \beta \times M_{i}\) is strictly increasing in
residual-bandwidth advantage, so better PP paths receive larger weights
among admissible positive-bandwidth paths. DP keeps standard ECMP
hashing on the same admissible set. The per-tier weight computation is
separable and linear in \textbar P\textbar, and evaluating it across all
QP groups is O(\textbar P\textbar{} + \textbar Q\textbar). $\square$

\section{PT-FRP: Parallelism-Tier Fast Recovery
Protocol}\label{pt-frp-parallelism-tier-fast-recovery-protocol}

\subsection{Phase 1a: Hardware FRR
Activation}\label{phase-1a-hardware-frr-activation}

Fig. 2 illustrates the PT-FRP state machine. Link failure triggers FRR
cutover to pre-computed backup paths in under 50 ms. Traffic keeps
flowing, but backup paths may see a sudden surge. A Local Agent on the
affected switch can therefore apply the coarse FRAP mark immediately on
overloaded backup paths, while the MCP telemetry plane reports the FRR
event to the Global Orchestrator within 10 ms for the later refinement
stage.

\subsection{Phase 1b: FRAP --- Algorithm
2}\label{phase-1b-frap-algorithm-2}

Algorithm 2 (FRAP: FRR-Triggered Rate Admission Pre-marking): Upon FRR
activation, each Local Agent first checks the affected backup paths for
an immediate post-cutover overload condition. If a backup path p
satisfies the local trigger in (11), the Local Agent applies a coarse
ECN pre-mark on p immediately [9]. In parallel, the Global
Orchestrator computes the aggregate redirected traffic and the aggregate
free bandwidth on the surviving backup set. Let Q\textsubscript{e*} be
the set of active QPs on the failed edge e*, r\textsubscript{q} the
current sending rate (Gbps) of QP q, and BW\textsubscript{free} the
aggregate free bandwidth across all FRR backup paths:

\begin{equation}
BW_{\mathrm{redirect}} = \sum_{q \in Q_{e^\ast}} r_q
\end{equation}

\begin{equation}
BW_{\mathrm{free}} = \sum_{p \in \mathrm{backup\_paths}} \left(C_p - U_p\right)
\end{equation}

If BW\textsubscript{redirect} / BW\textsubscript{free} \textgreater{}
$\theta_{\mathrm{FRAP}}$ (default 0.65), the Global Orchestrator refines
the asymmetric TP/PP/DP marks over the affected backup set.
ECN-responsive senders (e.g., DCQCN) begin sender-side rate reduction
after the first congestion-feedback RTT; for Theorem 2, only this first
sender-side decrease must arrive before the local surge window closes
(Table II; [21]). The immediate safety condition, however, is
path-local:

\begin{equation}
U_{p(t_0^+)} > C_p \times \theta_{\mathrm{FRAP}}
\end{equation}

where \(U_{p(t0 + )}\) is the immediate post-FRR load on backup path p,
\(C_{p}\) is that path's link capacity, and
\(\theta_{FRAP}\) is the local pre-mark threshold. Eq. (11) is the
path-local trigger for the immediate coarse FRAP mark. It is evaluated
independently per backup path, not on the aggregate \({BW}_{redirect}\)
/ \({BW}_{free}\) ratio.

\emph{Theorem 2 (FRAP Local No-xOFF Condition):} For any backup path p,
if Eq. (11) holds, $\theta_{\mathrm{FRAP}}$ \textless{}
$\theta_{\mathrm{PFC}}$, and T\textsubscript{local},p + T\textsubscript{CC}
\textless{} T\textsubscript{surge},p, then the local FRAP action
prevents PFC xOFF on p during the immediate post-FRR transient. The
later Global Orchestrator refinement preserves the intended
tier-asymmetric admission policy over the same recovery window.

Proof: By Eq. (11), the Local Agent marks backup path p as soon as its
post-cutover load exceeds \(C_{p} \times \theta_{FRAP}\). Because
$\theta_{\mathrm{FRAP}}$ \textless{} $\theta_{\mathrm{PFC}}$, this coarse mark
fires before the xOFF threshold is reached. Sender-side rate reduction
begins by t0 + T\textsubscript{local},p + T\textsubscript{CC}. Under
T\textsubscript{local},p + T\textsubscript{CC} \textless{}
T\textsubscript{surge},p, that first reduction arrives before the
backup-path surge window closes. The local action therefore buys safety
before the slower global refinement; the later Global Orchestrator step
only redistributes already-safe rates into the intended TP/PP/DP. $\square$

\subsection{Phase 2a: PT-ECMP Path
Assignment}\label{phase-2a-pt-ecmp-path-assignment}

Once FRAP settles (T\textsubscript{FRAP} = 15 ms), the Global
Orchestrator reruns Algorithm 1 to get fresh tier-stratified ECMP
weights. These get pushed in parallel to fabric switches over MCP in
under 200 ms, replacing the uniform FRR backup assignments with per-tier
routes consistent with the stabilized post-fault path set. Because ECMP
weights are programmed per-tier (3 tiers $\times$ \textbar P\textbar{} paths),
not per-QP, the switch ternary content-addressable memory (TCAM)
footprint is O(\textbar P\textbar) and fits within commodity switch
capacity.

\subsection{Phase 2b: CETPQM --- Algorithm
3}\label{phase-2b-cetpqm-algorithm-3}

Algorithm 3 (CETPQM): For each active job j $\in$ J, query
$\tau_j$ (time elapsed since last checkpoint) from the
training runtime or job scheduler; DCGM [14] provides complementary
GPU/job telemetry. Polling staleness $\leq$ 1 s is negligible relative to
30-min checkpoint intervals. Define per-job priority:

\begin{equation}
\mathrm{Priority}(j) = \min\left(\tau_j, T_{\mathrm{ckpt}}\right) \times N_j \times c_h
\end{equation}

Since checkpoint-restart loses at most one checkpoint interval,
sunk-compute exposure is capped: w\textsubscript{j} =
min($\tau_j$, T\textsubscript{ckpt}) $\times$ N\textsubscript{j} $\times$
c\textsubscript{h}. Sort J descending by Priority(j). Execute QP
migration in sorted order where each rack independently activates its
local QPs via rack-parallel dispatch (Lemma 1). The portfolio
sunk-compute loss is:

\begin{equation}
L(\sigma) = \sum_j w_j C_j(\sigma)
\end{equation}

where C\textsubscript{j}($\sigma$) is the completion time of job j under
migration order $\sigma$, w\textsubscript{j} = min($\tau_j$,
T\textsubscript{ckpt}) $\times$ N\textsubscript{j} $\times$ c\textsubscript{h},
N\textsubscript{j} is the GPU count of job j, T\textsubscript{ckpt} is
the checkpoint interval, and c\textsubscript{h} is the GPU-hour cost
rate; in the reference deployment, N\textsubscript{j} = 2,048,
T\textsubscript{ckpt} = 30 min, and c\textsubscript{h} = \$3.44/GPU-hr
[26].

\emph{Theorem 3 (CETPQM Portfolio Loss Minimization):} Under equal
per-job migration time (which holds under rack-parallel dispatch; Lemma
1), greedy descending-priority ordering minimizes $L(\sigma)$ =
$\Sigma$\textsubscript{j} w\textsubscript{j} C\textsubscript{j}($\sigma$), the
weighted completion time of the migration schedule.

Proof by exchange argument: for any two adjacent jobs
j\textsubscript{i}, j\textsubscript{k} with w\textsubscript{i}
\textgreater{} w\textsubscript{k} and equal per-job migration time p
(justified by rack-parallel dispatch: each rack migrates a fixed number
of QPs per job determined by physical GPU placement), swapping their
order increases $L(\sigma)$ by (w\textsubscript{i} -- w\textsubscript{k}) $\cdot$ p
\textgreater{} 0. Therefore the descending-weight sort is optimal
[10]. $\square$

Corollary: For N=8 jobs with mean $\tau$=30 min, N\textsubscript{j}=2,048
GPUs, CETPQM reduces the weighted migration completion time (and thus
the vulnerability window for sunk-compute loss) by a factor proportional
to the dispersion of checkpoint elapsed times across concurrent jobs
versus random-order migration.

Lemma 1 (Rack-Parallel Migration Time Bound): Let N\textsubscript{e*}
denote the QPs displaced by the failure of edge e*, K the number of
racks, and n\textsubscript{r}, the maximum number of displaced QPs on
any participating rack. Under PRISM's MCP hierarchy with
rack-parallel dispatch via the out-of-band frontend control plane,
CETPQM (Theorem 3) completes priority-ordered migration within:

\begin{equation}
T_{\mathrm{CETPQM}} \leq T_{\mathrm{sort}}|J| + T_{\mathrm{fanout}} + \frac{n_r}{R_{\mathrm{local}}}
\end{equation}

where R\textsubscript{local} is the per-rack QP activation rate (QP/s),
T\textsubscript{sort} $\approx$ 0 ms for \textbar J\textbar{} = 8 concurrent
jobs, T\textsubscript{fanout} $\leq$ 10 ms, and n\textsubscript{r} = 16 in
the balanced reference single-link-failure case (this is the maximum
per-rack displaced-QP count when 128 GPUs per rack are spread over r = 8
uplinks). The dominant cost is therefore n\textsubscript{r} /
R\textsubscript{local} (converted to ms). In the balanced reference
single-link-failure case, the displaced QPs are spread approximately
evenly across K = 128 racks, so the maximum per-rack count is
n\textsubscript{r} = 16. In the worst-case stress test, set
n\textsubscript{r} = 128 as the bottleneck-rack count. Since QP-to-rack
assignment is fixed by physical GPU placement, rack-parallel dispatch
preserves Theorem 3's per-rack WSPT ordering. For a
single link failure in a three-tier Clos with r uplinks per ToR:

\begin{equation*}
N_{e^\ast} \leq \frac{N_{\mathrm{QP}}}{r}
\end{equation*}
\noindent\emph{($N_{\mathrm{QP}}$ is the total active QP count across the cluster; $r=8$ in rail-optimized 400G fabrics [6])}

With K = 128 racks: the balanced single-link-failure case gives a
maximum per-rack count of n\textsubscript{r} = 16 QPs, requiring
R\textsubscript{local} $\geq$ 21 QP/s (48 ms per QP). Substituting into (14)
at minimum R\textsubscript{local} = 21 QP/s: T\textsubscript{CETPQM} $\leq$ 0
+ 10 + 762 = 772 ms; conservatively, T\textsubscript{CETPQM} $\leq$ 800 ms.
Cold-path QP establishment (ibv\_modify\_qp INIT$\to$RTR$\to$RTS) yields
R\textsubscript{local} $\approx$ 300--1,000 QP/s, consistent with vanilla-verbs
baselines reported as two to three orders of magnitude slower than
optimized RDMA control planes [27]. In the worst case (full-cluster
remigration: bottleneck-rack n\textsubscript{r} = 128 QPs), the minimum
required rate is:

\begin{equation*}
R_{\mathrm{local}} \geq \frac{n_r}{T_{\mathrm{CETPQM}} - T_{\mathrm{fanout}}}
\end{equation*}

For T\textsubscript{CETPQM} $\leq$ 800 ms (14), this gives 128 / 0.790 s $\approx$
162 QP/s; Lemma 1 requires only 162 QP/s even in this worst case (14),
still below cold-path capacity. Pre-established backup QPs [2]
provide additional margin.

\subsection{Total Recovery Time}\label{total-recovery-time}

\begin{equation}
T_{\mathrm{recovery}} = T_{\mathrm{FRR}} + T_{\mathrm{FRAP}} + T_{\mathrm{PT\text{-}ECMP}} + T_{\mathrm{CETPQM}} \leq 2\,\mathrm{s}
\end{equation}

Substituting into (15): T\textsubscript{FRR} $\leq$ 50 ms, plus
T\textsubscript{FRAP} = 15 ms (settle), plus T\textsubscript{PT}-ECMP =
200 ms (MCP push), plus T\textsubscript{CETPQM} $\leq$ 800 ms (conservative
bound from (14), Lemma 1) = 1,065 ms \textless{} 2 s; (5) is satisfied.
The 800 ms migration budget provides 13--31$\times$ margin over the typical
case ((14): 16 QPs per rack at 300--1,000 QP/s, T\textsubscript{CETPQM}
= 26--63 ms). Phases 2a and 2b overlap (pipeline overlap factor 0.25),
so the serial sum is conservative.

\begin{figure}[htbp]
\centering
\includegraphics[width=0.98\columnwidth]{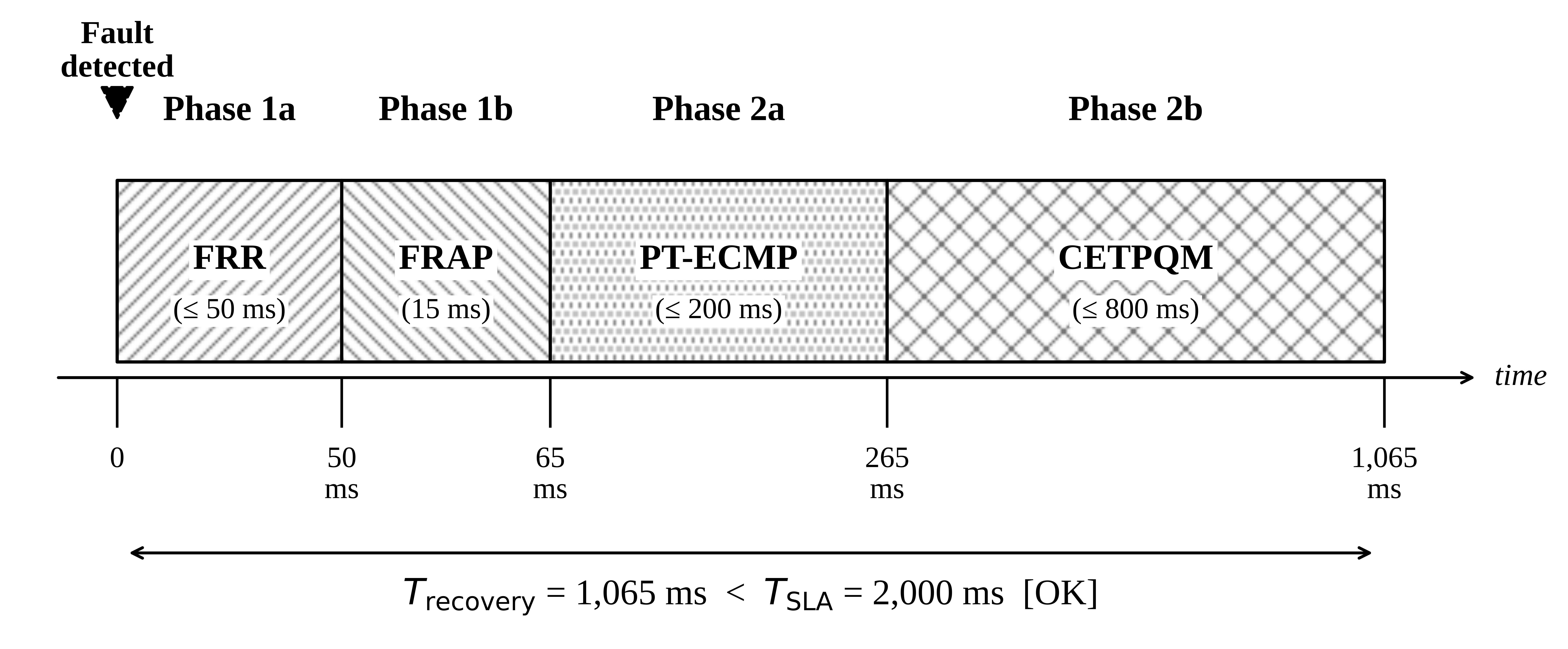}
\caption{PT-FRP state machine and timing diagram. Phase 1a: FRR activation ($\leq$50 ms) with an immediate switch-local coarse FRAP trigger on overloaded backup paths. Global FRAP refinement settles within 15 ms. Phase 2a: PT-ECMP path reassignment ($\leq$200 ms). Phase 2b: CETPQM migration ($\leq$800 ms). Total $\leq$ 2 s SLA.}
\label{fig:frap}
\end{figure}

\section{Telemetry Plane}\label{telemetry-plane}

PRISM maintains a seven-source telemetry registry, extending
packet-level telemetry [28] by correlating fabric-layer and
job-layer signals. All seven sources are polled concurrently; the
slowest source (DCGM, \textless{} 1 s) bounds overall detection latency.
Table I summarizes the sources, their latency targets, and which PRISM
mechanism they feed.

\begin{table}[htbp]
    \caption{PRISM Telemetry Registry (7 Sources)}
    \label{tab:telemetry}
    \centering
    \scriptsize
    \setlength{\tabcolsep}{2.6pt}
    \renewcommand{\arraystretch}{1.05}
    \begin{threeparttable}
    \begin{tabular}{@{}L{0.21\columnwidth}L{0.17\columnwidth}L{0.18\columnwidth}L{0.31\columnwidth}@{}}
    \toprule
    Source & Latency Target & Feed & Key Signal \\
    \midrule
    DCGM & $<1$ s & CETPQM & Job GPU stats \\
Host drop signals (eBPF) & $<100$ ms & MTTD & Silent drops \\
ECN marks & $<10$ ms & FRAP/PT-ECMP & BW saturation (FRAP); path quality (PT-ECMP) \\
FRR signal & $<10$ ms & FRAP/PT-ECMP & Fault location \\
NCCL logs & $<200$ ms & QTT & Tier mapping \\
Link util. & $<50$ ms & PT-ECMP & $U_p$ per path \\
Switch ASIC & $<50$ ms & MTTD & ASIC hangs \\
    \bottomrule
    \end{tabular}
    \end{threeparttable}
    \end{table}

\section{Evaluation}\label{evaluation}

\subsection{Reference Deployment
Parameters}\label{reference-deployment-parameters}

Our reference setup is a 16,384-GPU cluster with 128 GPUs per rack on a
three-tier 400G Clos fabric. The fault rate is $\lambda_{\mathrm{fault}}$ $\approx$
16,384 / 50,000 $\approx$ 0.328 faults/hr (MTBF $\approx$ 3.05 hr), rounded
conservatively to 0.33 for fault-count calculations [1]. We use
c\textsubscript{h} = \$3.44/GPU-hr, the on-demand rate for 8$\times$H100 SXM
instances [26]. Checkpoints happen every 30 minutes. Eight training
jobs run concurrently, each on about 2,048 GPUs. Table II has the full
parameter list; all cost results scale linearly with c\textsubscript{h}.

\begin{table}[htbp]
    \caption{Key Timing Assumptions and Sensitivity}
    \label{tab:timing}
    \centering
    \scriptsize
    \setlength{\tabcolsep}{3.4pt}
    \renewcommand{\arraystretch}{1.06}
    \begin{threeparttable}
    \begin{tabular}{@{}L{0.16\columnwidth}L{0.17\columnwidth}L{0.18\columnwidth}L{0.41\columnwidth}@{}}
    \toprule
    Parameter & Value & Source & Sensitivity \\
    \midrule
    $T_{\mathrm{FRR}}$ & $\leq 50$ ms & [29] & [29] targets 10s of ms; $\leq 50$ ms is conservative \\
$T_{\mathrm{CC}}$ & $\approx$ one RTT to first sender-side decrease & [21] & Theorem 2 needs only the first sender-side decrease: $T_{\mathrm{local}} + T_{\mathrm{CC}} < T_{\mathrm{surge}}$ \\
$T_{\mathrm{local}}$ & sub-ms & Switch-local fast action [9] & Path-local coarse mark; outside the 15 ms global-refinement budget \\
$T_{\mathrm{FRAP}}$ & 15 ms & FRAP global refinement\\(Phase 1b) & Includes controller-side refinement after the local mark \\
$T_{\mathrm{surge}}$ & $\approx 5$ ms & Buffer fill time & Theorem 2 requires only $T_{\mathrm{local},p} + T_{\mathrm{CC}} < T_{\mathrm{surge},p}$ \\
$T_{\mathrm{MCP}}$ ($T_{\mathrm{fanout}}$ in Lemma 1) & $\leq 10$ ms & MCP design & Nominal 10 ms; see $T_{\mathrm{PT\text{-}ECMP}}$ sensitivity \\
$T_{\mathrm{PT\text{-}ECMP}}$ & 200 ms & MCP push (Section V) & $200 + (T_{\mathrm{MCP}} - 10)$ ms; at $T_{\mathrm{MCP}}=50$ ms: 240 ms, $T_{\mathrm{recovery}}=1{,}105$ ms $< 2$ s \\
$R_{\mathrm{local}}$ & $\geq 21$ QP/s (typ.) / 162 QP/s (worst) & Lemma 1 & Cold-path 300--1,000 QP/s; 13--31$\times$ margin \\
$\lambda_{\mathrm{fault}}$ & $\approx 0.33$/hr & [1], [23] & 419 unexpected interruptions / 54 days [23]; $\approx 3.05$ hr between faults [1] \\
$T_{\mathrm{ckpt}}$ & 30 min & GPU-memory [1] & MTTR independent of $T_{\mathrm{ckpt}}$ \\
$\theta_{\mathrm{PFC}}$ & 0.75 & Per-port xOFF threshold (Section III) & Sets the xOFF boundary above the local FRAP trigger \\
$\theta_{\mathrm{FRAP}}$ & 0.65 & Local pre-mark threshold; operator-tunable & Must satisfy $\theta_{\mathrm{FRAP}} < \theta_{\mathrm{PFC}}$ \\
$\mathrm{MTTR}_{\mathrm{baseline}}$ & 2--10 min & Assumption; consistent with $\sim$5 min recovery-time estimate in [1] & At 2 min: $A=98.9\%$; at 10 min: $A=94.8\%$; PRISM result (7) independent of baseline \\
    \bottomrule
    \end{tabular}
    \begin{tablenotes}[flushleft]
    \footnotesize
    \item[a] Composition check: Under worst-case independent parameter degradation ($T_{\mathrm{FRR}}=50$ ms, $T_{\mathrm{MCP}}=50$ ms, $R_{\mathrm{local}}$ at cold-path minimum), $T_{\mathrm{recovery}} = 50 + 15 + 240 + 800 = 1{,}105$ ms, within the 2 s SLA (5). This transient-headroom focus is consistent with prior RDMA analyses showing that PFC can amplify congestion through head-of-line blocking and congestion spreading during abrupt load shifts [30].
    \end{tablenotes}
    \end{threeparttable}
    \end{table}

\subsection{Per-Tier Recovery
Transient}\label{per-tier-recovery-transient}

Fig. 3 shows a reference per-tier throughput trajectory during a single
fault under PT-FRP. At t = 0, the failed link collapses throughput
across all tiers. Within about 65 ms, FRR + FRAP restore traffic on
backup paths, but not uniformly: TP recovers to near-full throughput
first, while DP is intentionally throttled more aggressively during the
transient. The exact transient percentages depend on the chosen FRAP
weights and the post-cutover backup-path split, so Fig. 3 should be
interpreted as a reference trajectory rather than as a universal
closed-form percentage output. The key analytical guarantee from Theorem
2 is the local no-xOFF condition on the affected backup paths, not a
cascade-probability bound.

\begin{figure}[htbp]
\centering
\includegraphics[width=0.98\columnwidth]{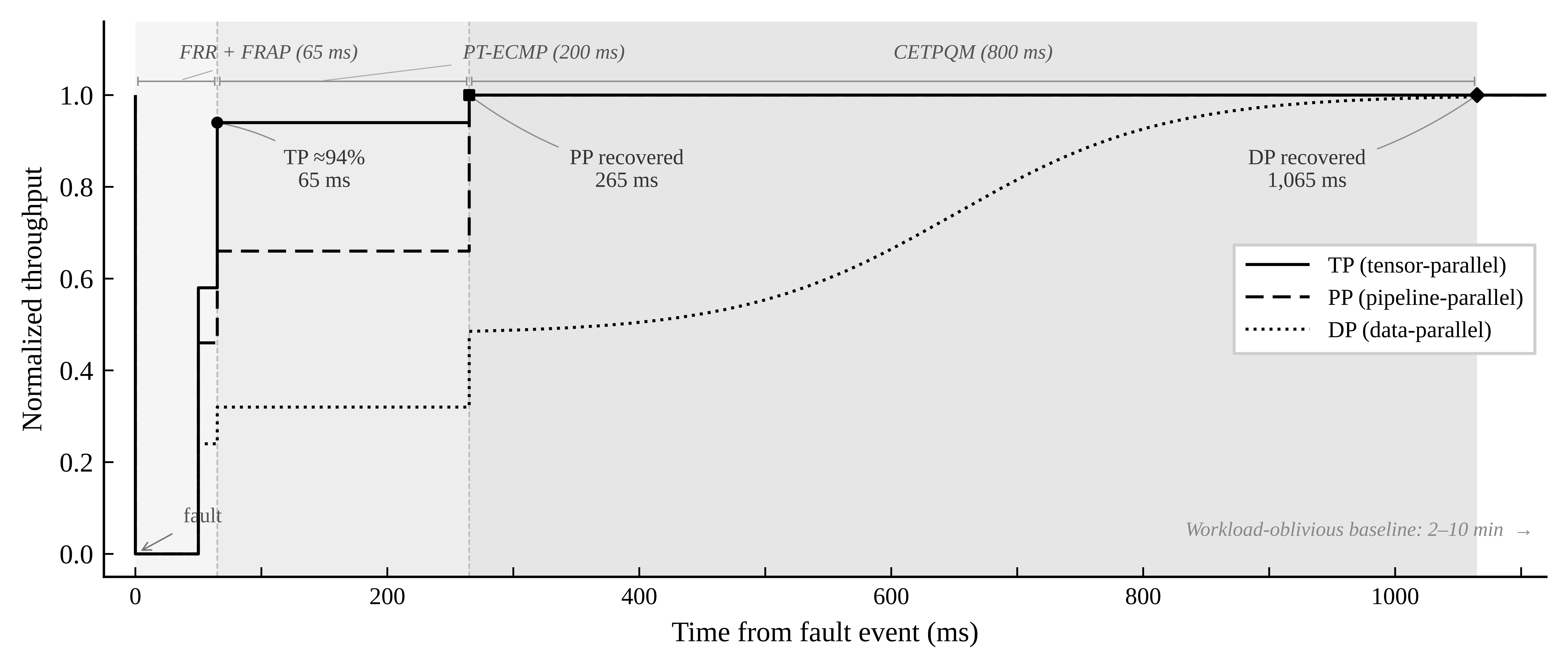}
\caption{Reference analytical per-tier normalized throughput during a single fault event under PT-FRP. TP reaches near-full throughput first after FRR + FRAP and returns to full throughput by about 265 ms after PT-ECMP recomputation (Theorem 1); PP also reaches full throughput by about 265 ms; DP returns by 1,065 ms after CETPQM priority migration (Theorem 3). Under a restart-based checkpoint baseline, useful throughput remains at zero for about 2-10 minutes.}
\label{fig:throughput}
\end{figure}

\subsection{PT-ECMP and CETPQM Phases}\label{pt-ecmp-and-cetpqm-phases}

Between 65 and 265 ms (Fig. 3), PT-ECMP swaps out the tier-blind FRR
assignments for collective-coherent paths tuned to each tier. TP and PP
flows hit full throughput by t $\approx$ 265 ms on latency-matched routes. If
PT-ECMP were absent, standard ECMP would scatter QPs from a single TP
AllReduce ring across paths with 2--4$\times$ latency differences, creating a
straggler bottleneck. From 265 to 1,065 ms, CETPQM runs priority-ordered
QP migration, ranking jobs by Priority(j) = min($\tau_j$,
T\textsubscript{ckpt}) $\times$ N\textsubscript{j} $\times$ c\textsubscript{h}
(Theorem 3). DP flows reach full throughput at t $\approx$ 1,065 ms. The order
follows the SLA hierarchy from Theorem 0: TP first (65 ms), then PP (265
ms), then DP (1,065 ms).

\subsection{Availability Impact}\label{availability-impact}

Fig. 4 shows the cluster-level service-availability impact. Cluster
availability is A = MTBF / (MTBF + MTTR). This A metric is distinct from
the rollback-waste model in (1): here it measures repair-time
availability, and only under the simplifying assumption that downtime
dominates fault-visible lost work does it act as an operator-facing
proxy for effective training time [31]. With baseline
checkpoint-restart (MTTR = 2-10 min; Table II) and MTBF $\approx$ 3.05 hr
[1], baseline service availability is 94.8\%-98.9\% (1.3-2.0 nines)
and the cluster loses 95-454 hours/year to recovery. With PRISM, the
slowest tier (DP) recovers in 1,065 ms. Service availability rises to
$\approx$99.99\% (4.0 nines). Annual downtime drops to about 51 minutes. The
short recovery window pays a second dividend: it shrinks the probability
that a new fault arrives while recovery is still in progress. Fault
arrivals are modeled as Poisson as a first-order approximation;
correlated or bursty arrivals would increase overlap risk beyond this
estimate. The overlap probability per fault is 1 - exp(-$\lambda$ $\times$
T\textsubscript{recovery}). For a 10-minute MTTR baseline, that is
5.35\% per fault, or about 155 overlapping events per year. A 2-minute
MTTR cuts it to 1.09\% ($\approx$32/year). Each overlap forces
sequential recovery, piling on additional downtime. PRISM's 1,065 ms
recovery window reduces this to 0.0098\% (approximately one overlapping
event every 3.5 years). Recovery-during-recovery essentially disappears
as an operational concern. With 95\% confidence from Poisson fault-count
variance, total annual downtime is 51.3 $\pm$ 1.9 min.

\begin{figure}[htbp]
\centering
\includegraphics[width=0.78\columnwidth]{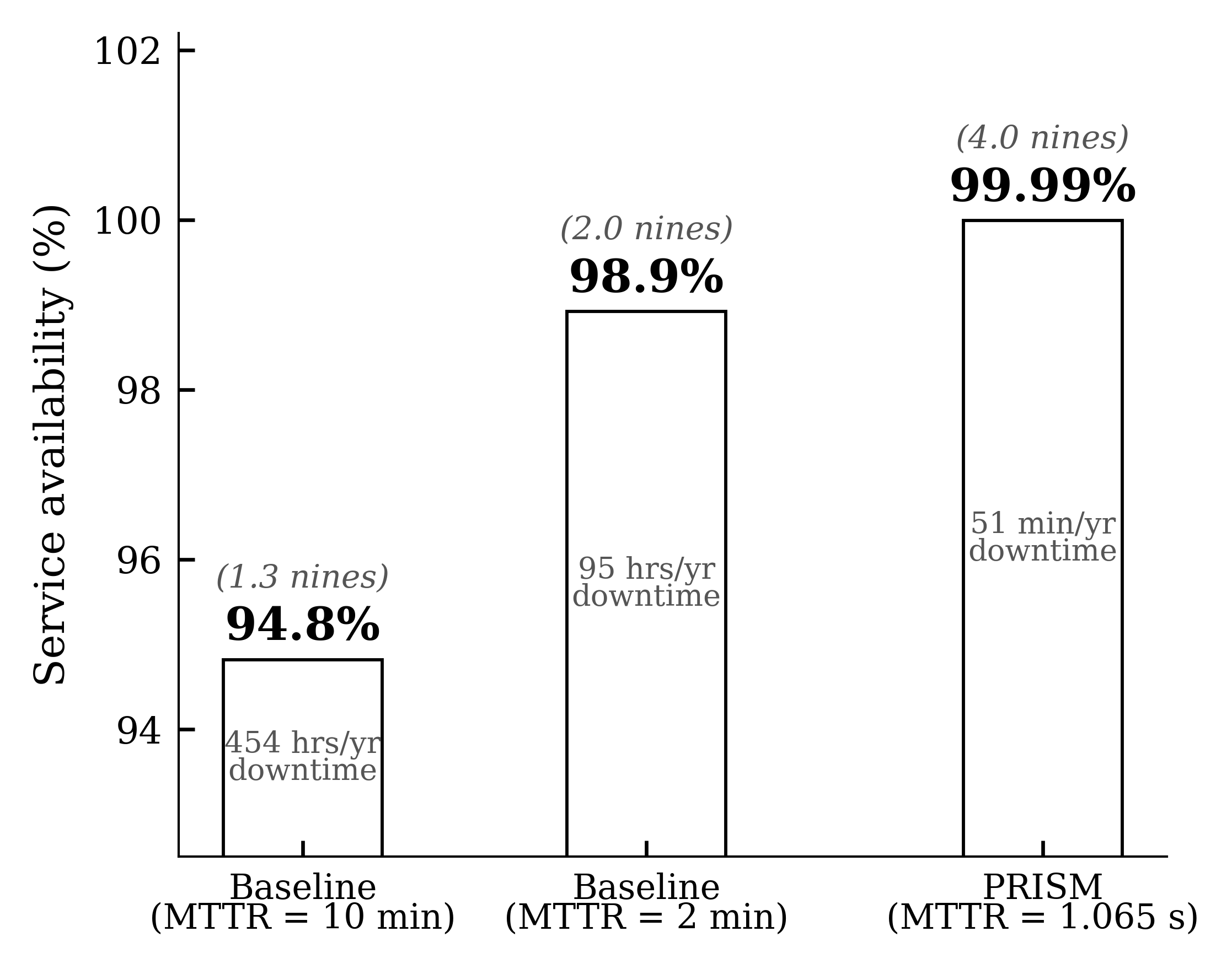}
\caption{Projected service availability under reference parameters (Table II). Conservative (10 min MTTR) and optimistic (2 min MTTR) baselines shown. Under the all-fault MTBF, PRISM improves availability from 1.3-2.0 nines to 4.0 nines, reducing annual downtime to 51 minutes. If PRISM is scoped only to the Network Switch/Cable category (8.4\% of unexpected interruptions [23]), the effective fabric-scope MTBF becomes $\approx$ 3.05 / 0.084 $\approx$ 36.3 hr, and service availability improves from $\approx$ 99.543\%-99.908\% to $\approx$ 99.9992\%.}
\label{fig:availability}
\end{figure}

\subsection{Economic Exposure Model}\label{economic-exposure-model}

Monetizing the GPU-hour waste from (1): C\textsubscript{loss} =
W\textsubscript{loss} $\times$ c\textsubscript{h}. Under reference parameters
(Table II), C\textsubscript{loss} $\approx$ 16,384 $\times$ \$3.44 $\times$ 0.25 hr $\times$ 0.33/hr
$\times$ 8,760 $\approx$ \$40.7M/yr, or about \$14,100 per fault across
\textasciitilde2,890 annual events. This is an all-fault upper bound
because (1) uses the whole-cluster fault rate. If PRISM is scoped to the
Network Switch/Cable class (8.4\% of unexpected interruptions [23]),
the fabric-addressable annual exposure is approximately 0.084 $\times$ \$40.7M
$\approx$ \$3.42M/yr. PRISM reduces the service-interruption cost of that
fabric-addressable subset to about \$17 per event; the remaining
non-fabric share requires complementary systems [2], [3],
[7], [11]. At \$17 per fault versus \$14,100 baseline, any
reasonable deployment cost is recovered within the first few fault
events.

\subsection{Empirical Validation on a Real 4x H100 NCCL
Testbed}\label{empirical-validation-on-a-real-4x-h100-nccl-testbed}

We complement the analytical 16,384-GPU model with a real single-node 4x
H100 SXM testbed running PyTorch 2.4.1+cu124 and NCCL 2.20.5. A single
node cannot faithfully reproduce FRR cutover, PFC pause propagation, or
cross-node QP remigration, so this section does not claim full
end-to-end PRISM validation; instead, it directly tests the two premises
closest to the fabric loop on real hardware: strong TP/PP/DP tier
sensitivity and the benefit of de-intensifying background collectives
during stress.

The full run uses 200 TP iterations, 120 PP iterations, 60 DP
iterations, and 200 overlap iterations after warmup. Figs. 5-8 report
four views: two tier-sensitivity plots and two overlap plots. Each data
point records the maximum latency across ranks for that iteration,
matching the straggler-sensitive collective critical path.

Tier-sensitivity probe: TP uses a 4 MiB all-reduce with no compute gap,
PP a 32 MiB broadcast with a 2 ms gap, and DP a 256 MiB all-reduce with
a 10 ms gap. On one rank we inject additional compute delay $\Delta$ $\in$ \{0, 1,
2, 4, 8\} ms each iteration. Fig. 5 shows p95 slowdown. At $\Delta = $ 1 ms, TP
rises to 7.02x p95 slowdown, versus 1.57x for PP and 1.13x for DP; at $\Delta$
= 8 ms, TP reaches 36.6x, PP 3.52x, and DP 2.21x. This directly supports
PRISM's design premise that TP is far less tolerant of
post-fault perturbation than PP and DP.

\begin{figure}[htbp]
\centering
\includegraphics[width=0.88\columnwidth]{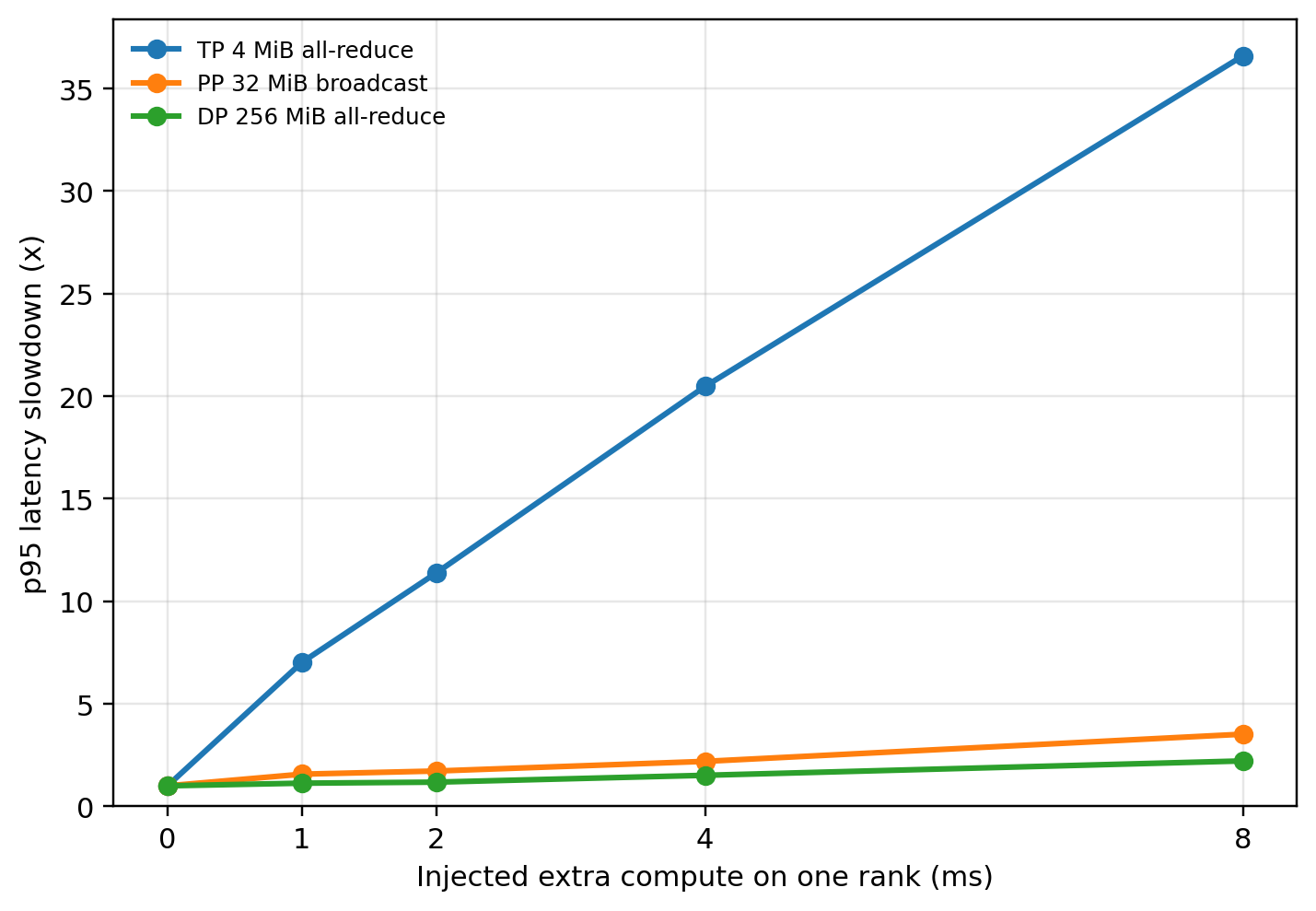}
\caption{Real 4x H100 tier-sensitivity probe. p95 latency slowdown versus injected extra compute on one rank. TP is far more delay-sensitive than PP and DP.}
\label{fig:slowdown}
\end{figure}

Fig. 6 grounds the relative result in absolute latency. TP p95 latency
grows from 0.248 ms at $\Delta = $ 0 to 1.739 ms at 1 ms, 5.072 ms at 4 ms, and
9.063 ms at 8 ms; PP and DP start from larger absolute latencies but
exhibit much smaller relative inflation. The experiment therefore
validates the ordering signal PRISM exploits: a perturbation that is
modest for DP can already be severe for TP.

\begin{figure}[htbp]
\centering
\includegraphics[width=0.88\columnwidth]{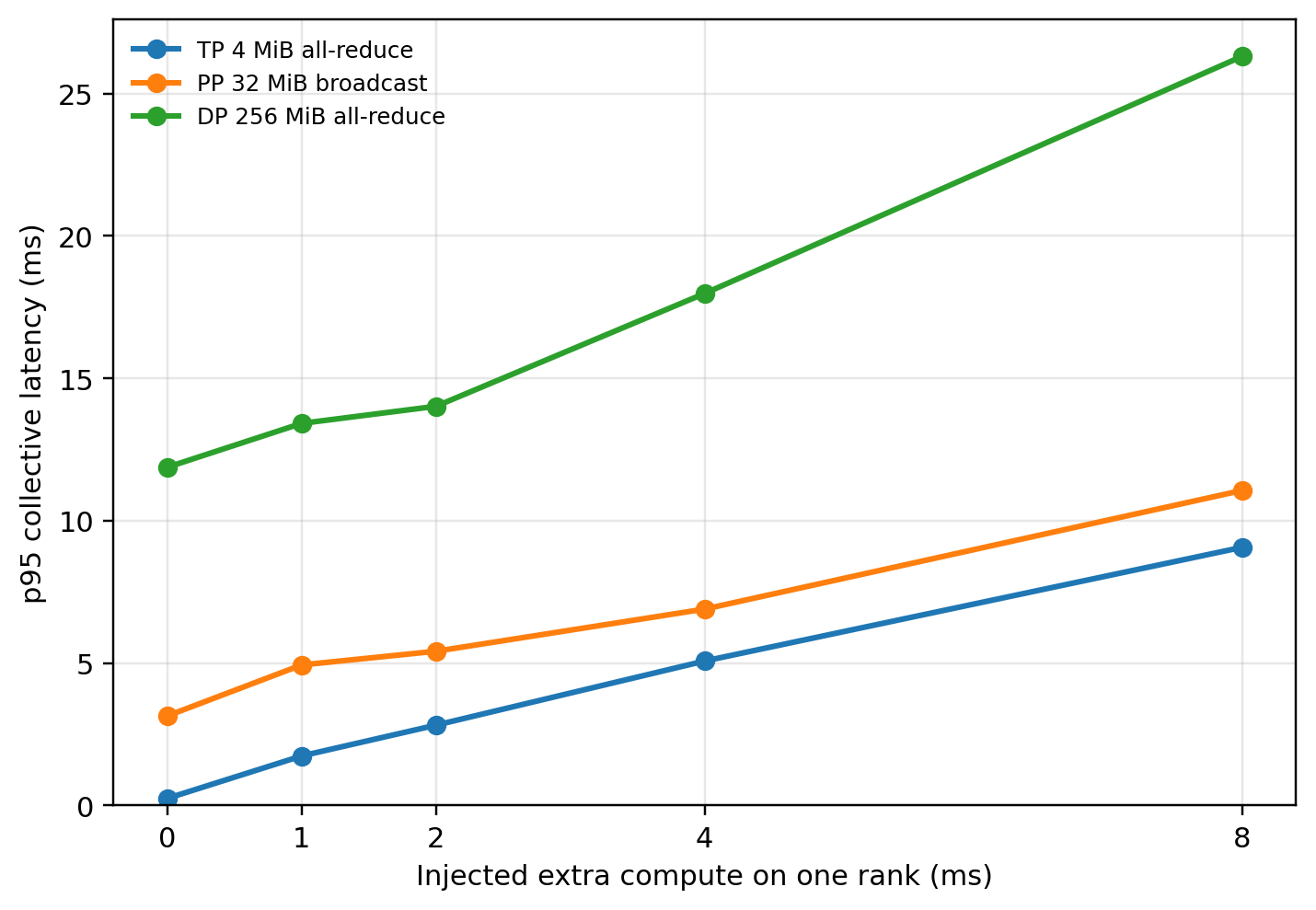}
\caption{Real 4x H100 tier-sensitivity probe. Absolute p95 collective latency versus injected extra compute on one rank.}
\label{fig:absolute-latency}
\end{figure}

Overlap probe: a 4 MiB TP all-reduce runs either alone, contended with a
256 MiB background all-reduce every iteration, or with that background
throttled to every fourth iteration. Fig. 7 summarizes TP p95 latency
and Fig. 8 shows the full empirical distribution. Continuous overlap
raises TP p95 latency from 0.252 ms to 0.626 ms (2.49x), whereas
throttling reduces it to 0.131 ms - 0.52x of TP-only and 4.78x lower
than the fully contended case. This is not a literal FRR/PFC
implementation, but it gives real-GPU evidence for
FRAP's qualitative objective: restraining background
traffic materially protects TP tail latency during transient stress.

\begin{figure}[htbp]
\centering
\includegraphics[width=0.88\columnwidth]{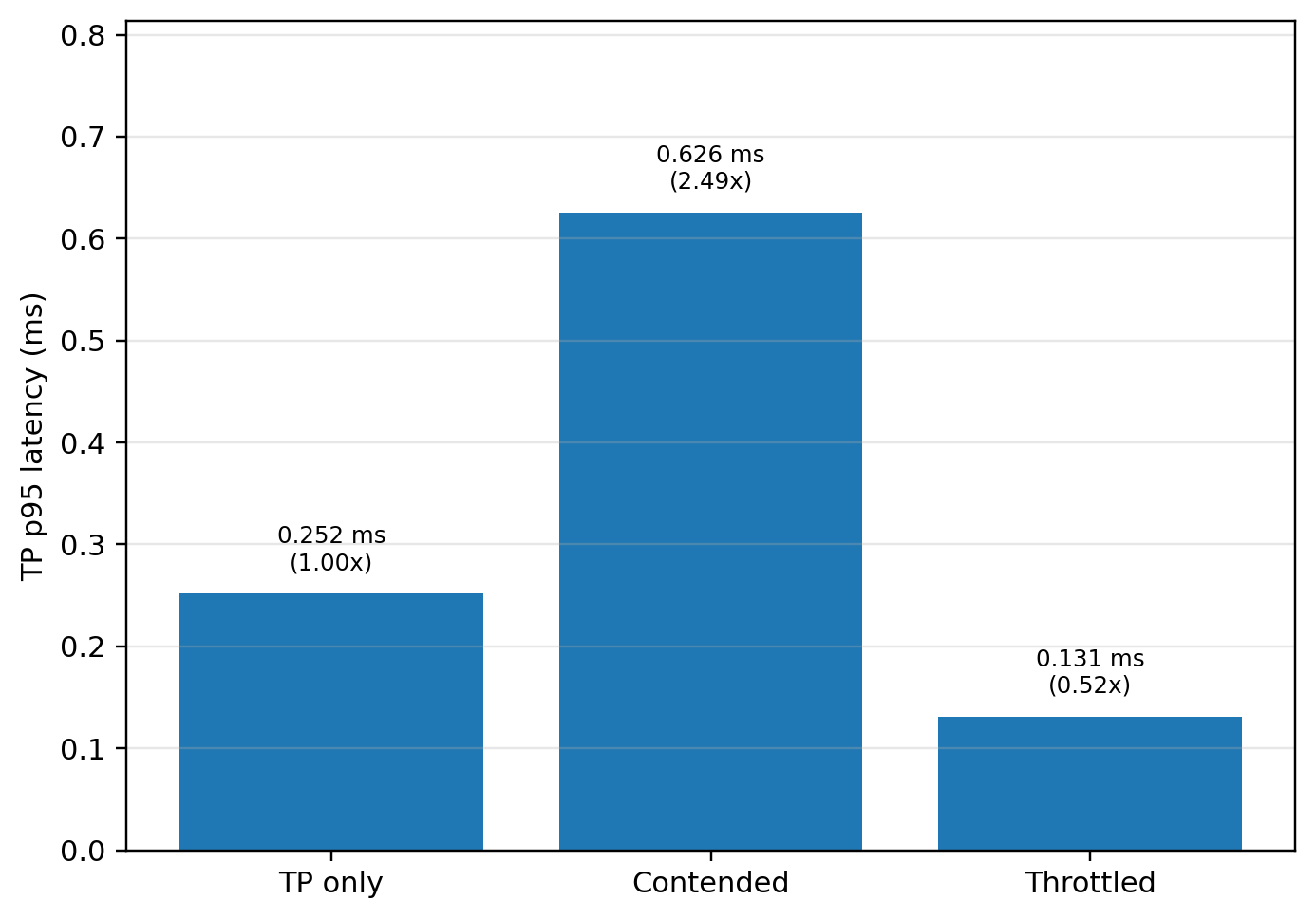}
\caption{Real 4x H100 overlap probe. TP p95 latency under TP-only, fully contended, and throttled background modes. Lower is better.}
\label{fig:overlap-bar}
\end{figure}

\begin{figure}[htbp]
\centering
\includegraphics[width=0.88\columnwidth]{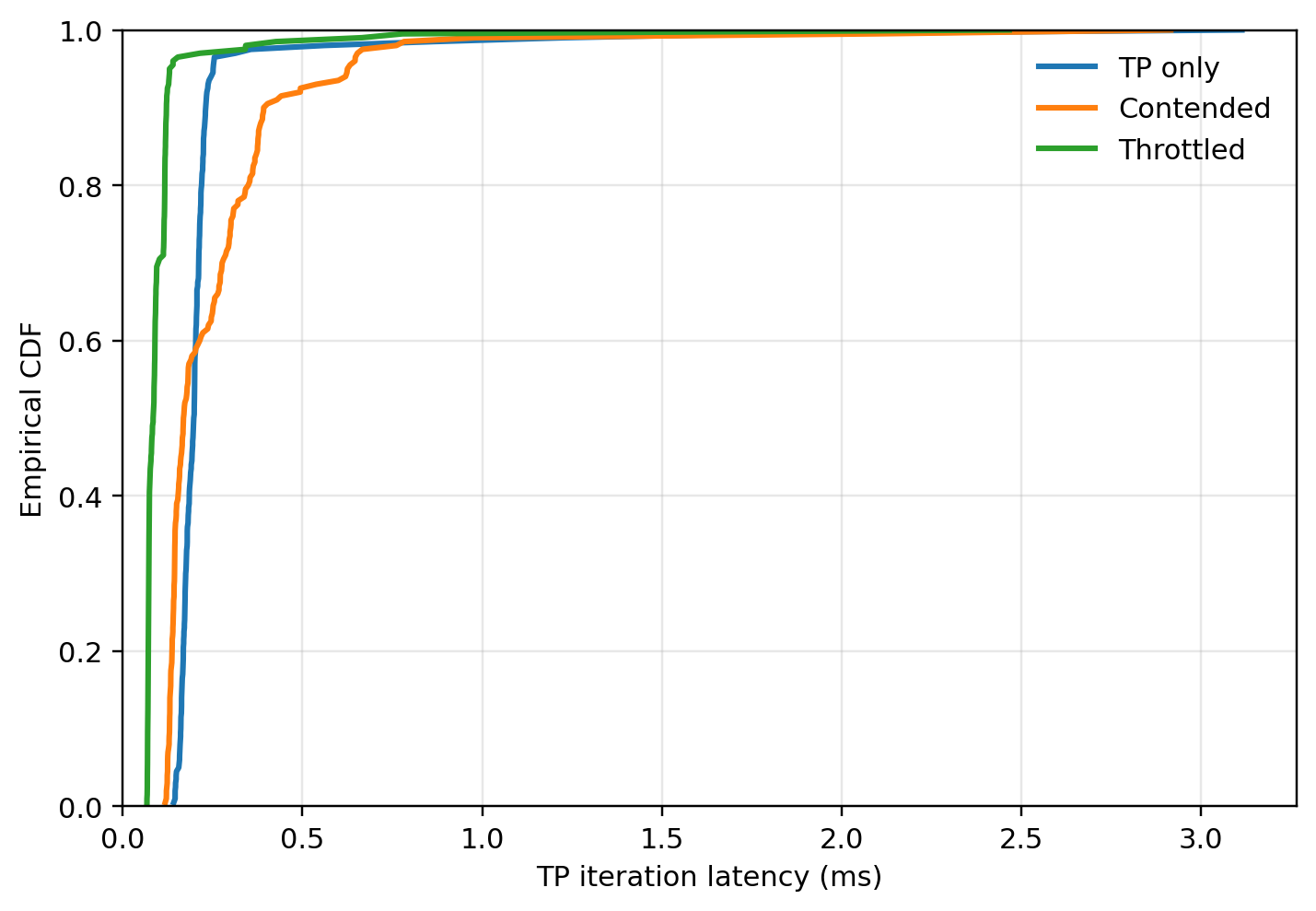}
\caption{Real 4x H100 overlap probe. Empirical CDF of TP iteration latency. Throttling shifts the full distribution left and sharply suppresses the tail relative to the contended case.}
\label{fig:overlap-cdf}
\end{figure}

\section{System Architecture}\label{system-architecture}

PRISM operates as a three-tier MCP agent hierarchy: (1) Local Agents at
each ToR switch monitor FRR/link-down events, link utilization, and ECN
marks and can apply a coarse ECN pre-mark immediately on overloaded
backup paths after cutover [9]; (2) Rack Agents on GPU server nodes
execute PRISM's host-side packet-drop signal collection
via eBPF hooks, DCGM polling, and local QP activation, aggregating
per-rack telemetry (one per rack, K=128); (3) the Global Orchestrator
maintains the full QTT, refines FRAP decisions over the 15 ms window,
and coordinates CETPQM migration ordering (Lemma 1). All inter-tier
communication uses the out-of-band frontend control plane, designed for
sub-10 ms propagation latency; the first FRAP coarse mark is local and
therefore does not sit on that slower path.

Table III summarizes the literature gap: to our knowledge, PRISM is the
only system in this comparison providing PT-ECMP, CETPQM, and FRAP
simultaneously at the fabric layer. ICCL [11] is the closest
library-layer reliability result, but it does not provide tier-aware
fabric-layer rerouting, transient admission, or checkpoint-aware
restoration ordering. Adaptra [5] and FT-HSDP [7] provide
partial tier awareness but do not operate at the network/fabric layer.

\begin{table}[htbp]
    \caption{Literature Gap Analysis}
    \label{tab:gap}
    \centering
    \scriptsize
    \setlength{\tabcolsep}{2.2pt}
    \renewcommand{\arraystretch}{1.05}
    \begin{threeparttable}
    \begin{tabular}{@{}L{0.18\columnwidth}C{0.11\columnwidth}C{0.13\columnwidth}C{0.11\columnwidth}L{0.30\columnwidth}@{}}
    \toprule
    System & PT-ECMP & CETPQM & FRAP & Tier Aware \\
    \midrule
    SHIFT [2] & No & No & No & None \\
ByteRobust [3] & No & No & No & None \\
R2CCL [4] & No & No & No & None \\
Adaptra [5] & PP-only & No & No & Partial (PP) \\
Gangidi [6] & No & No & Reactive & None \\
FT-HSDP [7] & No & No & No & Partial (DP) \\
ICCL [11] & No & No & No & None (library-layer NIC/QP fault tolerance) \\
PRISM (ours) & Yes & Yes & Yes & Full (TP/PP/DP)\textsuperscript{b} \\
    \bottomrule
    \end{tabular}
    \begin{tablenotes}[flushleft]
    \footnotesize
    \item[b] PRISM per-tier recovery milestones: TP reaches near-full throughput by about 65 ms; full TP and PP throughput by about 265 ms; DP by about 1,065 ms (Section VII). Gangidi [6] reactive PFC management. FT-HSDP [7] tier awareness is at the application layer, not the network/fabric layer.
    \end{tablenotes}
    \end{threeparttable}
    \end{table}

\section{Discussion}\label{discussion}

\subsection{Analytical Guarantees, Real-GPU Evidence, and Scale-Up
Path}\label{analytical-guarantees-real-gpu-evidence-and-scale-up-path}

We provide formal results for each PT-FRP phase (Theorems 1-3):
tier-consistent PT-ECMP weight construction on the FRAP-stabilized path
set, a sufficient local no-xOFF condition for FRAP, and equal-time
optimal CETPQM ordering. The phases must execute in causal order: FRR
backup paths have to exist before FRAP can pre-mark them, the local FRAP
mark buys immediate safety, the Global Orchestrator then refines those
rates, PT-ECMP updates routing on the stabilized path set, and CETPQM
finally sequences the remaining migration work. The real 4x H100 results
now add hardware evidence for the two premises closest to this loop: TP
is empirically far more delay-sensitive than PP and DP, and simple
restraint of background collectives materially reduces TP tail latency
under overlap. The current single-node setup does not expose cross-rack
FRR or post-fault QP remigration, so CETPQM and the 1,065 ms cluster
recovery path remain analytically characterized in this submission. The
immediate next step is multi-node validation with the same workload,
fault, and metric schema, either on a larger RDMA testbed or via
full-scale SimAI [32].

\subsection{FRAP Threshold
Calibration}\label{frap-threshold-calibration}

The choice of $\theta_{\mathrm{FRAP}}$ = 0.65 is motivated as follows. The PFC xOFF pause
threshold is 0.75 of buffer capacity in the reference deployment, so
0.65 leaves about 13\% headroom below xOFF. In the revised theorem, Eq.
(11) is a path-local trigger condition rather than a closed-form
cascade-probability model. Production tuning should therefore calibrate
$\theta_{\mathrm{FRAP}}$ against measured transient queue growth and observed PFC events on
the target fabric, not against the deleted probabilistic interpretation
of Eq. (11). Adaptive threshold learning remains a planned extension.

\subsection{QTT Accuracy}\label{qtt-accuracy}

QTT relies on operator-configured UDP source-port bands that must remain
consistent with the NCCL job launcher. This is a deliberate PRISM
deployment choice: RoCEv2 already uses the UDP source port as an opaque
ECMP flow identifier [25], while NCCL's communicator
trafficClass is complementary QoS metadata rather than a TP/PP/DP port
assignment [33]. Misclassification can occur in two scenarios: (i) a
framework update changes port conventions, or (ii) a job explicitly
overrides the default assignments. In both cases, the fail-safe
classifies unrecognized flows as DP. This is a conservative default: it
prevents low-priority traffic from receiving TP-tier treatment (no false
promotion), but any misclassified TP flow would receive a suboptimal
path until the operator updates the port configuration. Critically, QTT
does not reclassify flows mid-job; misclassification affects only jobs
launched after a convention change, giving operators a detection window.
Runtime validation via NCCL communicator-ID cross-checks or sFlow-based
flow classification are planned as defense-in-depth extensions.

\subsection{Scope}\label{scope}

PRISM addresses fabric-level link and switch failures in homogeneous
RDMA training fabrics. The system assumes a dedicated backend training
network, consistent with current hyperscale AI training practice
[6]. Network interface card (NIC)-level failures are handled by
RDMA-layer systems such as SHIFT [2] and ICCL [11]; GPU and host
failures require application-layer recovery [3], [7]. The
whole-cluster availability projection uses the all-fault MTBF, whereas
the pure-fabric calculation below uses only the Network Switch/Cable
share of interruptions (8.4\% in [23]) as its scope. Under that
scope, PRISM raises fabric-scope availability from approximately
99.543\%-99.908\% (for 10 min to 2 min baseline MTTR) to 99.9992\%,
while the remaining fault classes are addressed by complementary systems
[3], [7], [11]. The 99.99\% figure in the abstract remains
the conservative whole-cluster result using the $\approx$3.05 hr all-fault MTBF
from [1]. Combining PRISM with application-layer fault tolerance
(e.g., ByteRobust [3] for machine eviction, FT-HSDP [7] for
replica-level recovery) would address the full fault spectrum. The
current paper already includes a small empirical micro-evaluation; the
immediate next step is to scale the same workload and fault schema in
SimAI [32] to 16,384-GPU discrete-event simulation with
PRISM's tier-differentiated modules. Expert-parallel
(EP) collectives in Mixture-of-Experts architectures [34] map
naturally to the existing QTT framework as an additional tier. EP
All-to-All dispatch and combine traffic exhibit latency characteristics
between PP and DP in the Theorem 0 hierarchy, suggesting a min-max
latency objective across dispatch targets. Adaptive ECN-threshold tuning
in the style of ACC [35] is orthogonal future work for calibrating
$\theta_{\mathrm{FRAP}}$ on production fabrics. Extension to heterogeneous fabrics
(InfiniBand + RDMA over Converged Ethernet (RoCE)) is an open research
question. PRISM's own control plane is not
fault-tolerant in the current design: Global Orchestrator failure would
suspend FRAP, PT-ECMP, and CETPQM decisions until restart, defaulting to
tier-blind FRR recovery for subsequent link failures. FRR (Phase 1a) is
unaffected, as it operates on pre-computed backup paths that activate
concurrently with link failure detection (Section IV-B) without
orchestrator involvement.

\section{Conclusion}\label{conclusion}

PRISM is, to our knowledge, the first network fault recovery mechanism
for hyperscale AI training that is workload-aware. The core insight is
simple but consequential: in the reference deployments of Theorem 0,
tensor-parallel, pipeline-parallel, and data-parallel collectives span
roughly a 16x range in latency tolerance, and prior recovery systems -
including recent library-layer reliability work such as ICCL [11] -
do not provide a unified tier-aware fabric-recovery mechanism across
these tiers. PRISM couples tier-consistent PT-ECMP routing,
FRAP's sufficient local no-xOFF condition, and CETPQM
migration ordering under a single post-fault recovery loop, with formal
results in Theorems 1-3. Under the reference 16,384-GPU model, PRISM
completes end-to-end recovery in 1,065 ms and raises projected service
availability from 94.8\% to about 99.99\%, with pure fabric-scope
availability reaching about 99.9992\%. The real 4x H100 empirical study
strengthens the paper by validating two key premises on production-class
hardware: TP collectives are much more delay-fragile than PP/DP, and
throttling background overlap materially protects TP latency tails. We
believe per-parallelism-tier recovery is a useful new evaluation axis
for this class of systems. The next step is multi-node failover and
CETPQM validation at larger scale.

\balance

\end{document}